\pdfoutput=1
\documentclass[conference]{IEEEtran}
\IEEEoverridecommandlockouts

\usepackage{amsmath, amssymb, amsthm}
\usepackage{algorithm}
\usepackage{algorithmic}
\usepackage{bm}
\usepackage{pifont}
\usepackage{soul}
\usepackage{float}
\usepackage{makecell}
\usepackage{multirow}
\usepackage{rotating}
\usepackage{array}
\usepackage{tabularx} 
\usepackage{booktabs}
\usepackage{subcaption}
\usepackage{graphicx}
\usepackage{xcolor}
\usepackage{cite}
\usepackage[hidelinks]{hyperref}
\usepackage{xspace}

\newcolumntype{C}[1]{>{\centering\arraybackslash}m{#1}}
\newcolumntype{Y}{>{\centering\arraybackslash}X}

\theoremstyle{plain}
\newtheorem{theorem}{Theorem}
\newtheorem{corollary}{Corollary}

\theoremstyle{remark}
\newtheorem*{remark}{Remark}

\newcommand{\myparatight}[1]{\smallskip\noindent{\bf {#1}:}~}
\newcommand{\alg}{DT-Ops\xspace}

\title{\alg: Freshness-Guaranteed Operational Digital Twins for Real-Time Open RAN Control}

\author{
		\IEEEauthorblockN{
            Zifan Zhang$\IEEEauthorrefmark{1}$,
            Mingzhe Han$\IEEEauthorrefmark{2}$,
            Kannan Srinivasan$\IEEEauthorrefmark{2}$,
            Yuchen Liu$\IEEEauthorrefmark{1}$
 }
		\IEEEauthorblockA{
		$\IEEEauthorrefmark{1}$North Carolina State University, USA,
        $\IEEEauthorrefmark{2}$The Ohio State University, USA
		}
}

\begin{document}

\maketitle

\setlength{\textfloatsep}{4pt}
\setlength{\intextsep}{4pt}
\setlength{\floatsep}{4pt}
\setlength{\jot}{4pt}
\setlength{\abovedisplayskip}{4pt}
\setlength{\belowdisplayskip}{4pt}

\begin{abstract}
O-RAN moves closed-loop control into xApps that operate on near-real-time timescales,
where a flawed policy can degrade live key performance indicators (KPIs) within milliseconds.
Operators still approve these xApps through offline validation and staged rollout spanning days to weeks, and the physical network keeps drifting while they wait.
A digital twin (DT) is the natural place to test a candidate policy, yet prior DTs pursue fidelity and go stale within one coherence interval.
Our insight is that an operational DT must be both accurate and fresh, requiring provably bounded staleness rather than merely higher fidelity.
We present \textbf{\alg}, a real-time operational DT for O-RAN scheduling control that maintains a streaming replica of the live network, continuously reconciled with the physical RAN, and screens each candidate xApp before deployment.
We prove a worst-case bound on the DT's metrics-layer skew, so every rollout starts from bounded staleness.
On that fresh DT, a drift calibrator preserves the replica's accuracy and a fidelity selector holds the loop inside the compute budget on commodity hardware.
We implement \alg on the POWDER testbed atop OpenAirInterface 5G New Radio, with one over-the-air UE and seven emulated UEs. Experiments confirm its freshness, fidelity, affordability, and safety.

\end{abstract}

\section{Introduction}

Cellular networks are now critical infrastructure, with emergency calls, payment systems, and the daily connectivity of billions resting on them.
Yet operators continuously deploy configuration changes, software updates, and new control logic, each cleared by pre-deployment validation.
When that validation fails, the consequences can propagate at national scale.
A recent configuration change took the Rogers nationwide network offline for a day, after the operator's pre-deployment review had cleared it against a network state that no longer held when it went live~\cite{crtc2024xona}.
About nineteen months later, a software change that had passed lab testing disrupted the AT\&T mobile network within minutes, affecting roughly 125 million devices nationwide~\cite{fcc2024att}.
The FCC postmortem attributed the failure in part to offline testing that did not capture \textit{live-network} conditions.
Both incidents point to the same problem: validation was performed against a stale representation of the system, and its assumptions no longer held when the change reached production.

The Open Radio Access Network (O-RAN) architecture is importing this failure structure into a far faster control loop.
O-RAN disaggregates the base station (the gNB) into components steered by RAN Intelligent Controllers (RICs)~\cite{polese2023understanding, bonati2020open}, and third-party xApps, control applications hosted on the RIC, increasingly reshape scheduling at millisecond granularity.
Real-time control points such as EdgeRIC~\cite{ko2024edgeric} expose per-Transmission-Time-Interval (TTI) scheduler-weight injection, and learned schedulers now compete with classical ones from the xApp layer~\cite{longhi2025tailoran, tsampazi2024pandora}.
A flawed per-TTI policy can therefore degrade live key performance indicators (KPIs) within milliseconds, while the evidence used to approve it is hours to weeks old.
The staleness gap between validation and deployment widens exactly as the control timescale shrinks.
This leads to the central systems question: \textit{How can a scheduling policy be validated against the current network state, rather than against a stale snapshot of the past?}

The answer used in commercial deployments today is offline validation followed by staged rollout, a process the O-RAN ecosystem itself identifies as a major bottleneck~\cite{oran2024otic}.
This workflow typically spans days to weeks, and the channel keeps drifting through the staging window.
Live A/B testing instead exposes real subscribers to an unverified policy.
Operators therefore freeze their scheduler in practice, foreclosing the agility O-RAN was designed to deliver.
Hyperscale clouds closed the same velocity-versus-safety gap with always-on validation backed by a fresh view of the running system~\cite{li2020gandalf}.
The RAN lacks an equivalent capability because its ground-truth KPIs evolve every TTI.

\begin{figure}[t]
  \centering
  \includegraphics[width=0.8\columnwidth]{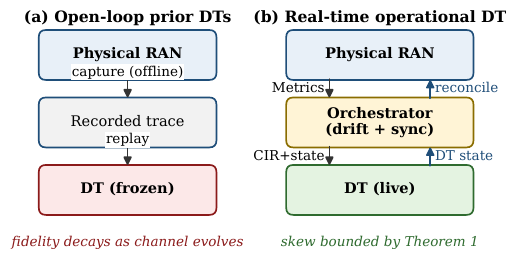}
  \caption{Architectural contrast. \textbf{(a)} Prior RAN DTs replay a recorded snapshot open-loop, so fidelity decays as the channel evolves. \textbf{(b)} The operational DT closes the loop, synchronizing to the physical network with a formally bounded skew.}
  \label{fig:blindspot}
\end{figure}

A digital twin (DT)~\cite{zhang2026dnt} can provide that ground truth by running each candidate policy on a live virtual replica of the network.
Yet prior DTs largely pursue higher fidelity.
Fidelity alone is insufficient because the operator's concern is not whether the DT accurately reflects a past network state, but whether it faithfully represents the network state now~\cite{bonati2024twinning}.
Our key insight is that an operational DT must be \textit{both} accurate and fresh.
To achieve \textit{accuracy}, the DT anchors its dynamics in the known 3GPP Medium Access Control (MAC) structure and learns only a low-dimensional residual online.
To achieve \textit{freshness}, it keeps the staleness of its metrics-layer state provably bounded, so every rollout starts close to the current network state.
To this end, we build the DT not as a higher-fidelity simulator or emulator, but as a \emph{real-time operational system}, a closed-loop framework that continuously synchronizes its state with the physical RAN.
We realize this real-time operational DT as \textbf{\alg} (Fig.~\ref{fig:blindspot}), which maintains a streaming replica of the MAC state of the gNB.
Particularly, the replica is continuously updated from per-TTI network measurements and periodically re-anchored to the physical network through a reconciliation protocol with a proven worst-case skew bound.
At each invocation, \alg replays every candidate xApp through parallel DT rollouts.
A candidate is approved only if its calibrated confidence interval (CI) indicates a positive performance gain and no rollout violates a hard block error rate (BLER) safety constraint.

To date, no existing DT family meets this need, as Table~\ref{tab:dt-taxonomy} summarizes for the three established families.
1) \emph{Task-oriented} DTs fit a regressor to historical KPIs and go stale within one channel coherence interval, the brief window over which the radio channel holds roughly constant~\cite{li2022sim2real, zhang2025transferring};
2) \emph{Replay-based} DTs feed a recorded channel through a simulator and are offline by construction~\cite{polese2021colORan, iye2025owdt, mamaghani2026tinytwin};
3) \emph{World-model} DTs learn generative dynamics whose forward pass is GPU-bound and exceeds the per-TTI budget~\cite{rezazadeh2025agentic, chai2025mobiworld}.
Conflict-mitigation DTs evaluate actions in the loop but bound neither the freshness of the view nor the safety of the deployment step~\cite{giannopoulos2025comix}.
Closest, closed-loop calibrated DTs track live measurements, yet they run at a coarse cadence and bound neither the DT-to-real lag nor the safety of the deploy step~\cite{ruah2025bridge, sun2023learnaugment, hossen2026opentwin}.
We therefore introduce a new class, the real-time operational DT.
It treats the physical network as a noisy observation to be continuously reconciled, which makes a freshness bound meaningful.

\begin{table*}[t]
\centering
\caption{DT paradigms for the O-RAN control loop, one column per paradigm and one row per deployment property required of per-TTI operation.
The real-time operational DT class is defined by meeting all of them at once.}
\label{tab:dt-taxonomy}
\small
\begin{tabular}{@{}lcccc@{}}
\toprule
\textbf{Requirement} & \textbf{Task-oriented} & \textbf{Replay-based} & \textbf{World-model} & \textbf{Real-time operational} \\
\midrule
Per-decision cost & low & high & extremely high & low \\
Update frequency & rare retrain & offline re-record & offline retrain & per TTI \\
Drift behavior & silent decay & invalid capture & needs fine-tune & streaming correction \\
Ranking guarantee & none & none & none & calibrated CI \\
Sync metric & n/a & n/a & n/a & TTI skew bound \\
Reality assumption & ground truth & ground truth & ground truth & noisy observation \\
\midrule
\textbf{Representative work} & \cite{li2022sim2real, manalastas2024sim2dt, zhang2025transferring} & \cite{polese2021colORan,iye2025owdt,mamaghani2026tinytwin} & \cite{rezazadeh2025agentic,chai2025mobiworld,liu2025dualmind} & \alg (ours) \\
\bottomrule
\end{tabular}
\end{table*}

However, building this operational DT on commodity hardware raises four coupled challenges, each motivating a key component of \alg.
First, MAC state reaches the DT over a network with unknown delay and jitter, so \alg runs a reconciliation protocol that synchronizes the metrics-layer state and bounds its skew in closed form
(\S\ref{ssec:sync}).
Second, even a well-calibrated channel model can become stale within seconds while the DT keeps emitting plausible outputs, so \alg\ monitors a joint divergence between real and predicted metric distributions and triggers recalibration only when it reflects genuine model drift (\S\ref{ssec:drift}).
Third, full-fidelity physical-layer (PHY) emulation requires approximately $5$\,ms of computation per $1$\,ms TTI in our profiling (\S\ref{ssec:e3}), so \alg\ employs a fidelity selector that dynamically switches among three PHY abstraction tiers (\S\ref{ssec:fidelity}).
Fourth, deployment decisions must be made from a limited number of inherently noisy rollouts, so \alg\ requires a counterfactual evaluator that couples a percentile-bootstrap confidence interval to a hard per-TTI safety predicate (\S\ref{ssec:oracle}).

These four components yield our main contributions, summarized below. \alg\ consumes only a per-TTI metric stream and a scheduler-weight hook (\S\ref{ssec:oran}), so it is agnostic to the underlying vendor, stack, and testbed.

\begin{list}{\labelitemi}{\leftmargin=1em \itemindent=-0.08em \itemsep=.05em}
    \item We propose a \emph{real-time operational DT} that recasts live xApp evaluation as a closed-loop decision and synchronizes it under a near-optimal worst-case skew bound (\S\ref{ssec:sync}).
    \item We employ a \emph{physics-anchored streaming filter} that hard-codes the 3GPP MAC finite state machine (FSM) as a structural prior and learns only a scalar channel-amplitude correction online (\S\ref{ssec:drift}), with a fidelity-model selector that holds the per-TTI budget on a commodity CPU (\S\ref{ssec:fidelity}).
    \item We design a \emph{counterfactual evaluator} that ranks policy candidates by parallel DT rollouts with percentile-bootstrap confidence intervals, deploys a candidate only when it clears a safety screen combining a hard per-TTI BLER predicate with the calibrated interval, and escalates its evaluation horizon on borderline candidates (\S\ref{ssec:oracle}).
    \item We demonstrate a \emph{hybrid over-the-air deployment} on POWDER~\cite{breen2020powder} with OpenAirInterface (OAI)~\cite{kaltenberger2020oai}, one live B210 link and seven emulated user equipments (UEs) on a shared gNB, validated across PHY, MAC, and control planes (\S\ref{sec:exp}).
\end{list}
 \section{Background and Preliminaries}
\label{sec:prelim}

\subsection{O-RAN Control Plane and Per-TTI Scheduling}
\label{ssec:oran}

The O-RAN architecture disaggregates the base station into a Central Unit (CU), a Distributed Unit (DU), and a Radio Unit (RU), connected by open interfaces and steered by two RICs at different time scales~\cite{polese2023understanding}.
The Near-Real-Time (Near-RT) RIC hosts xApps over the E2 interface, the standardized link between the RIC and the base station, at a 10\,ms to 1\,s cadence, while faster per-TTI control exists today only in research prototypes such as EdgeRIC~\cite{ko2024edgeric}.
\alg relies on an abstract interface contract, a per-TTI metric stream out of the DU and a per-TTI scheduler weight vector in return.
The metric stream carries, per Radio Network Temporary Identifier (RNTI), the Channel Quality Indicator (CQI), downlink and uplink BLER proxies, buffer-status reports (BSR), and queue-age estimates.
The weight vector biases the DU's MAC scheduler toward one UE over another.
EdgeRIC, our deployment target, realizes this contract through a Metrics protobuf over ZeroMQ (ZMQ).

Two facts about this contract matter:
1) the metric stream is the only state surface the xApp layer observes through a stable interface, so the reconciliation protocol (\S\ref{ssec:sync}) makes claims about the metrics-layer view, not hidden scheduler internals; 2) the weight injection at TTI rate spans xApp behavior from classical proportional-fair and MaxCQI schedulers to learned policies~\cite{tsampazi2024pandora, dai2025slicing}.
\alg therefore requires no new O-RAN interface and runs alongside the RIC as an evaluation service.

\subsection{Deployment Requirements for an Operational DT}
\label{ssec:operating-dt}

A RAN DT is a software replica of a base station and its radio environment in which control decisions are evaluated before reaching production~\cite{3gpp28561}.
Most prior DTs operate in open loop, with DT-to-real KPI agreement sometimes below 50\%~\cite{manalastas2024sim2dt}.
Advances like Sionna-based DT~\cite{hoydis2022sionna} and RFDT~\cite{chen2026rfdt} improve channel realism but do not address runtime synchronization.
An operational DT goes further: it runs in closed loop, continuously synchronizing with the physical network at the scheduler's cadence so its rollouts start close to the current network state.
We formulate this operational-DT problem through four deployment requirements that a per-TTI DT must satisfy simultaneously.
Consistent with O-RAN's roadmap, key challenges include synchronization, long-term trustworthiness, and the accuracy–latency tradeoff~\cite{oran2024dtenablers}.
The difficulty is meeting all four jointly under a shared compute budget, where improving one objective can degrade another.

\begin{list}{\labelitemi}{\leftmargin=1em \itemindent=-0.08em \itemsep=.05em}
    \item \emph{(i) Freshness.} The reconciliation protocol synchronizes the DT state to the physical metric stream at the scheduler's own cadence and bounds the residual skew.
    \item \emph{(ii) Fidelity.} The drift calibrator tracks the radio environment online, and a structural prior that hard-codes the FSM leaves only a single scalar channel correction to fit.
    \item \emph{(iii) Affordability.} The fidelity selector keeps the per-TTI evaluation cost within the compute budget, so the DT runs in real time on a commodity CPU.
    \item \emph{(iv) Safety.} The counterfactual evaluator issues a calibrated, hard-BLER verdict on candidate policies.
\end{list}

Specifically, some prior closed-loop calibrated DTs~\cite{ruah2025bridge, sun2023learnaugment} meet requirement (ii) alone, while not providing the safety-checked deployment verdict required by (iv).
Our \alg\ is the first deployed system to satisfy all four requirements within a per-TTI O-RAN control loop on commodity network hardware, requirements we view as essential for any operational DT that approves live control.
 \section{Methodology}
\label{sec:method}

\begin{figure*}[t]
  \centering
  \includegraphics[width=0.83\textwidth]{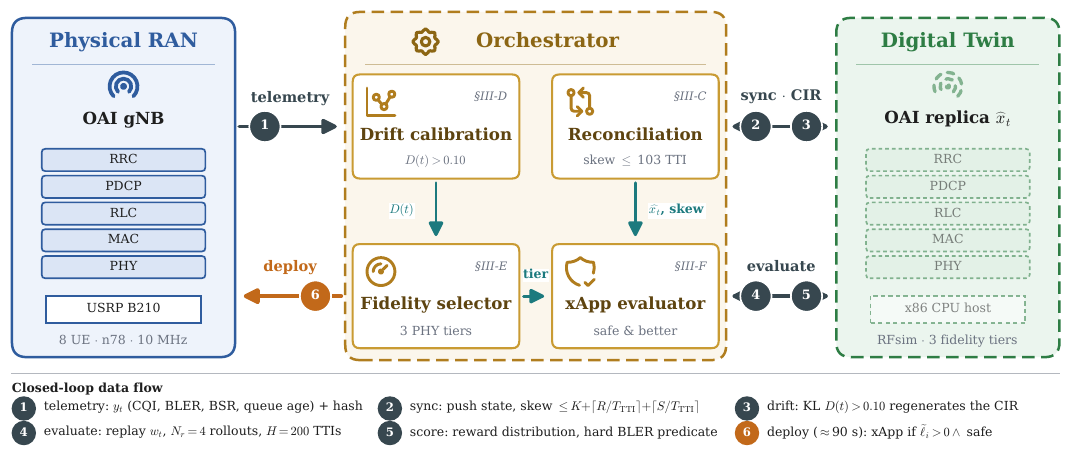}
  \caption{\footnotesize System overview of \alg. A physical RAN is mirrored by a DT running the same 5G NR stack in RFsim on a commodity CPU. A central orchestrator runs the four mechanisms (\S\ref{ssec:sync}--\S\ref{ssec:oracle}), synchronizing the DT, evaluating candidate xApps on it, and deploying only an approved policy.}
  \label{fig:arch}
\end{figure*}

\alg builds a real-time operational DT of the physical RAN with a physics-anchored streaming filter, then uses that DT to evaluate per-TTI scheduling xApps before deployment.
The four mechanisms (\S\ref{ssec:sync}--\S\ref{ssec:oracle}) are coupled: the evaluator depends on the synchronization bound and the fidelity selector, the selector responds to the drift signal, and the protocol reuses the calibrator's observation windows.

\subsection{Problem Statement}
\label{ssec:problem}

We model the physical RAN as a discrete-time system that a DT can mirror.
Time is slotted at the TTI granularity. At each slot \textit{t}, the physical state $x_t$ comprises, for each UE, its channel quality, MAC-layer backlog, and recent throughput, which together determine the scheduler's per-TTI decisions.
The state evolves as $x_{t+1} = f(x_t, w_t)$ under the applied scheduler weights $w_t$ and a non-stationary channel, where $f$ is unknown but anchored in the 3GPP MAC structure.
A scheduler never sees $x_t$ directly, but observes only the metric stream $y_t$, a delayed and noisy sample of $x_t$ carrying per-RNTI CQI, BLER, buffer status, and queue age.
The DT keeps its own state $\widehat{x}_t$, advanced under the same $f$ and calibrated from $y_t$, so it can stand in for $x_t$.
We define the per-UE staleness of $\widehat{x}_t$ relative to $x_t$ as the skew $L^u(\tau)$, measured in TTIs at wall-clock time $\tau$ and bounded in the following \S\ref{ssec:sync}. 

A candidate xApp is a control policy $\pi_i$ that maps the observed KPIs to a per-TTI weight vector, $w_t = \pi_i(y_t)$, exactly the surface a real-time control point such as EdgeRIC exposes in~\cite{ko2024edgeric}.
Given a deployed policy $\pi_0$ and $M$ candidate policies $\{\pi_1, \ldots, \pi_M\}$, the deployment decision determines, using only DT rollouts, whether each $\pi_i$ is safe on the physical RAN and is expected to improve a scheduling reward.
A safe procedure returns a verdict triple $(\widehat{\Delta}_i, [\ell_i, u_i], \text{safe}_i)$ for every candidate policy.
The triple holds three quantities: 1) a point estimate $\widehat{\Delta}_i$ of the expected per-TTI reward improvement over $\pi_0$; 2) a calibrated confidence interval $[\ell_i, u_i]$ that absorbs evaluation noise, paired with a bias margin for the effect of an imperfect DT state; 3) a safety predicate $\text{safe}_i$, which is true only if no rollout observes a BLER exceeding an operator-chosen budget $\beta$ at any TTI.
Deployment proceeds only when the bias-corrected lower bound is positive and the predicate holds, formalized as the deploy rule in later Eq.~\eqref{eq:deploy-gate}, whose bias margin is bounded by Corollary~\ref{cor:bias}.
The procedure must finish within a TTI-compatible wall-clock budget, reduce routine user exposure to zero, and tolerate channel non-stationarity.

\subsection{System Architecture with Three-Layer Data Flow}
\label{ssec:arch}

As shown in Fig.~\ref{fig:arch}, the DT must mirror the physical RAN using only interfaces available in a commodity O-RAN deployment.
To do so, \alg requires three capabilities: 1) a gNB that exports per-TTI measurements through an E2-KPM-style interface, 2) a real-time scheduler-weight hook, and 3) a commodity CPU host on which the DT executes.
The scheduler-weight hook is not yet part of an O-RAN-standard surface, so \alg targets any deployment that exposes equivalents of these three interfaces.
We implement the control plane and the four DT maintenance mechanisms within a central orchestrator, serve UEs through a physical gNB running on the real-side host, and execute an identical 5G NR software stack on the DT-side host.
RFsim~\cite{kaltenberger2020oai}, a CPU-native software radio, reconstructs the physical layer from a channel impulse response (CIR), represented by a finite set of complex channel taps. The orchestrator maintains synchronization and drives DT execution through three flows operating at different timescales.

The \emph{physical-layer} flow reads per-RNTI CQI and BLER from the physical gNB, feeds the drift calibrator, and regenerates a sparsified or full-tap CIR that drives DT's software radio.
The \emph{medium-access} flow intercepts each per-TTI metrics frame at the DU, annotates it with a TTI sequence number and a per-UE state hash, forwards it to the orchestrator, and responds to reconciliation requests.
The \emph{decision} flow launches parallel rollouts on a small set of DT replicas with different fidelities, replays each candidate xApp at the TTI granularity through the same scheduler-weight interface, and collects the resulting reward distributions.
The three flows are decoupled so slow reconciliation never blocks fast drift calibration, while the evaluator samples DT replicas asynchronously without serializing the physical RAN's control path.

\myparatight{Full-stack DT}
\looseness=-1 Both the physical RAN and the DT execute the complete 5G NR protocol stack rather than a PHY-only surrogate. Consequently, the MAC scheduler, the Radio Link Control (RLC) and Packet Data Convergence Protocol (PDCP) layers, and the Radio Resource Control (RRC) plane operate in the DT exactly as on the physical side. This fidelity is essential because the evaluator's reward function combines signals spanning multiple layers, while the safety predicate depends on the tail behavior of MAC-layer BLER, which cannot be faithfully reproduced by a PHY-only DT.

\subsection{Bounded Metrics-Layer State Synchronization}
\label{ssec:sync}

First, every rollout executed by the xApp evaluator is initialized from the DT's current state, $\widehat{x}_t$.
If this state lags behind the physical RAN, every counterfactual rollout is biased from the outset.
We therefore bound this lag in the worst case with a reconciliation protocol that synchronizes the real-side and DT-side views of each metric frame $y_t$.

\myparatight{Protocol}
\looseness=-1 The orchestrator establishes a non-blocking reconciliation channel with the physical RAN. Before exporting each per-TTI metrics frame, the physical RAN annotates it in place with four metadata fields: a monotonically increasing TTI sequence number, a microsecond-resolution timestamp, a per-UE state hash, and a global state hash. The per-UE hash is computed over the scheduler-relevant state, including CQI, the BLER proxy, retransmission status, buffer occupancy, and queue age. The global hash is then constructed by deterministically hashing the ordered sequence of per-UE hashes. Every \textit{K} TTIs, the DT initiates a reconciliation request containing its latest TTI sequence number and global state hash. Upon receiving the request, the physical RAN compares the reported global hash with its local state at the corresponding TTI. If the hashes match, it returns a one-byte acknowledgment, indicating that the DT remains synchronized. Otherwise, it returns the state of only the UEs whose hashes differ, enabling the DT to overwrite inconsistent UE states without retransmitting the complete state.
At $K = 100$ on eight UEs, the protocol exchanges one reconciliation message per $100$ TTIs, so the added control traffic stays well under $1$\,KB/s.

\myparatight{Skew definition}
Let $T_{\text{TTI}} = 1$\,ms be the 5G NR slot length at the lowest numerology, $t_{\text{real}}(\tau)$ be the most recent TTI sequence number the physical RAN has produced at wall-clock $\tau$, and $t^u_{\text{DT}}(\tau)$ be the one carried by DT's current state $\widehat{x}_t$ for UE $u$.
The DT advances upon receiving each forwarded metrics frame. Consequently, under normal operation, its state lags the physical RAN by only the one-way propagation delay.
When frames are delayed or lost, the state ages until the next reconciliation restores equality, so the reconciliation interval governs the worst case.
The per-UE metrics-layer skew is the staleness of DT's state in TTIs:
\begin{equation}
L^u(\tau)\ \triangleq\ t_{\text{real}}(\tau) \;-\; t^u_{\text{DT}}(\tau).
\label{eq:skew-def}
\end{equation}

\myparatight{Freshness guarantee}
With our reconciliation protocol, we prove that the DT state never lags the physical RAN by more than one reconciliation interval plus the transport delays, for any network jitter within the latency bounds.
We need this bound because an unbounded lag is an uncontrolled confound, where a rollout from a stale state can mistake an artifact of that lag for a genuine policy gain.
A bound turns staleness into a known quantity that the operator tunes through the interval $K$ and the evaluator absorbs as a bounded bias.

\textit{Assumptions:}
The proofs that follow rest on assumptions standard in distributed measurement and DT synchronization~\cite{kyriakakis2018ptp}.
\emph{A1. Lossless metric publishing.} The control point publishes one metric frame per TTI, and a gap in the TTI sequence number flags any loss.
\emph{A2. Hash collision resistance.} The truncated SHA-256 hash is collision-resistant over a session~\cite{nist2015fips180}.
\emph{A3. Bounded one-way latency.} The message serialization plus one-way transport latency is at most $S$.
\emph{A4. Bounded round-trip latency.} The reconciliation round trip is at most $R$, each taken as the maximum observed value.
\emph{A5. Bounded per-TTI reward.} The fairness-penalized per-TTI reward has magnitude at most $\bar r$ whenever the scheduler honors the standard maximum modulation and coding scheme, so two rollouts differ by at most $2\bar r$ in per-TTI reward.
\emph{A6. Bounded closed-loop memory.} Two coupled rollouts that differ only in their initial metrics state agree for every $t \geq L^\star$, the closed-loop mixing horizon, which we assume never exceeds the right-hand side of Eq.~\eqref{eq:skew-bound}, so the loop forgets a skew-induced initial gap within one reconciliation period. For a fixed weight, this holds whenever the MAC averaging memory is bounded by the reconciliation interval, and the measured prefix gap confirms it for state-dependent policies.

\begin{theorem}[Metrics-layer skew upper bound]
\label{thm:skew}
Let $S$ bound the message serialization plus one-way transport latency, $R$ bound the reconciliation request-reply round-trip time, and $K$ the reconciliation interval in TTIs.
Under Assumptions \emph{A1}--\emph{A4}, for every wall-clock time $\tau$ and every UE $u$, with probability at least $1 - 2^{-128}$ per reconciliation cycle,
\begin{equation}
L^u(\tau)\ \leq\ K \;+\; \left\lceil\frac{R}{T_{\text{TTI}}}\right\rceil \;+\; \left\lceil\frac{S}{T_{\text{TTI}}}\right\rceil.
\label{eq:skew-bound}
\end{equation}
\end{theorem}

\begin{proof}[Proof sketch] Two invariants drive the bound.
First, at the completion of a reconciliation cycle, the DT's anchored state equals the physical RAN's state up to the cycle's transport delay.
The matched-hash branch certifies per-UE equality up to a $2^{-128}$ collision term (A2), and the mismatched branch overwrites DT state outright.
The residual lag is therefore at most the response leg plus the one-way forwarding delay, $\lceil R/T_{\text{TTI}}\rceil + \lceil S/T_{\text{TTI}}\rceil$.
Second, the state's staleness between reconciliations grows by at most one TTI per elapsed TTI, accumulating at most $K$ TTIs before the next cycle completes.
Requests leave exactly $K$ TTIs apart and each completes within $R$, so the next completion arrives within $K$ TTIs plus one round trip of the previous anchor, and the round-trip term does not accumulate.
Summing them gives Eq.~\eqref{eq:skew-bound}.
\end{proof}

\begin{theorem}[Near-matching lower bound]
\label{thm:lower}
Consider any reconciliation protocol with interval $K \geq 1$ on a system where the physical RAN generates one metrics frame per TTI and the forward path incurs a one-way latency of at least $S$. Then there exists a pattern of frame delays and losses such that, for some $\tau$ and some UE $u$,
\begin{equation}
L^u(\tau)\ \geq\ K - 1 + \left\lceil\frac{S}{T_{\text{TTI}}}\right\rceil.
\label{eq:lower-bound}
\end{equation}
\end{theorem}

\begin{proof}[Proof sketch] The adversary drops the forwarded metrics frames and delivers the reconciliation response over the maximal one-way delay, so the freshly anchored state already lags by $\lceil S/T_{\text{TTI}}\rceil$ TTIs.
The protocol does not reconcile again for $K$ TTIs, during which the anchor ages by one TTI per elapsed TTI.
Sampling just before the next reconciliation completes gives Eq.~\eqref{eq:lower-bound}.
\end{proof}

\begin{corollary}[Skew-induced bias bound]
\label{cor:bias}
Under Assumptions \emph{A1}--\emph{A6}, the systematic bias of the empirical improvement $\widehat{\Delta}_i$ from its zero-skew counterpart $\Delta_i$, induced by the metrics-layer skew over an $H$-TTI rollout horizon, is bounded by
\begin{equation}
\bigl|\,\mathbb{E}[\widehat{\Delta}_i] \;-\; \Delta_i\,\bigr|\ \leq\ \frac{2\bar r}{H}\!\left(K + \left\lceil\frac{R}{T_{\text{TTI}}}\right\rceil + \left\lceil\frac{S}{T_{\text{TTI}}}\right\rceil\right).
\label{eq:bias}
\end{equation}
\end{corollary}

\begin{proof}[Proof sketch] Coupling the actual DT rollout to an idealized zero-skew rollout that shares the same channel realization, the two differ only in the initial metrics state.
By A6, the coupled rollouts agree for every $t \geq L^\star$, and on the prefix, each per-TTI reward differs by at most $2\bar r$ (A5 with the triangle inequality).
Averaging the prefix gap over the $H$-TTI horizon bounds the bias by $2 L^\star \bar r / H$, and bounding $L^\star$ by A6 gives Eq.~\eqref{eq:bias}.
\end{proof}

\begin{remark}
The upper bound Eq.~\eqref{eq:skew-bound} and the near-matching lower bound Eq.~\eqref{eq:lower-bound} differ by the round-trip term and one TTI, so no protocol could improve on Eq.~\eqref{eq:skew-bound} by more than that at a given interval $K$.
The worst case is also pessimistic for the typical case, since under i.i.d.\ sub-Gaussian one-way jitter with mean $\mu_J$ and scale $\sigma_J$ over a session of $T$ TTIs, the expected time-average skew is at most $K/2 + \lceil(\mu_J + \sigma_J\sqrt{2\log T})/T_{\text{TTI}}\rceil$ by a standard maximal inequality~\cite{boucheron2013concentration}.
Corollary~\ref{cor:bias} turns the freshness bound into a worst-case ceiling on the margin $\gamma$ that the deploy rule subtracts, so a staler DT only makes the evaluator more conservative on the improvement test, and never relaxes the independent safety predicate.
\end{remark}

\subsection{Drift-Aware Live Calibration}
\label{ssec:drift}

\looseness=-1 Second, bounded skew guarantees DT freshness but not accuracy, since the physical channel mapping the state $x_t$ to the observed metrics $y_t$ can drift within seconds under changing propagation conditions. Consequently, a small CQI error alone is insufficient, as the DT may match the marginal CQI distribution while producing an incorrect BLER distribution. To detect such semantic drift, the calibrator compares the metrics $y_t$ with the metrics predicted by the DT under the current state $\widehat{x}_t$. It constructs a joint histogram over the two observations, estimates their statistical divergence, and triggers calibration only when the divergence exceeds a predefined threshold.

\myparatight{Channel model}
The calibrator maintains a single scalar amplitude correction $s_{\text{amp}}$ that scales an exponentially decaying CIR over $N_{\text{tap}}$ (e.g. $100$) taps.
The mapping from CQI index $c$ to the calibrated tap is
\begin{equation}
h_k\bigl(c\bigr)\ =\ s_{\text{amp}}\ \cdot\ \sqrt{P_0\bigl(c\bigr)\,\cdot\,\kappa^k}\ \cdot\ e^{j\theta_k},
\label{eq:cir}
\end{equation}
where $P_0(c)$ is the first-tap power inferred from the TS 38.214 CQI-to-spectral-efficiency table~\cite{3gpp38214}, $\kappa \in (0,1)$ is the decay coefficient, and $\theta_k$ is a uniform random phase.
$P_0(c)$ is normalized and $s_{\text{amp}}$ acts as a multiplicative amplitude correction.
$\kappa = 0.85$ is fixed at session start from offline measurements of the radio front-end.
Only $s_{\text{amp}}$ is updated online, since a high-dimensional target overfits a short window.

\myparatight{Drift metric}
At TTI $t$, the calibrator holds a sliding window of $W$ paired observations $(\text{CQI}_{\text{real}}, \text{BLER}_{\text{real}}, \text{CQI}_{\text{DT}}, \text{BLER}_{\text{DT}})$ over the most recent paired TTIs.
Each pair is discretized into a $4 \times 4$ joint histogram over CQI and BLER, giving two 16-cell histograms $\widehat{p}_{\text{real}}$ and $\widehat{p}_{\text{DT}}$ on the same support.
The BLER bins partition $[0,1]$, e.g., at $\{0.01, 0.05, 0.10\}$, where the third threshold is the safety budget $\beta$. As such,
the drift metric is derived as a Kullback-Leibler (KL) divergence
\begin{equation}
D(t)\ =\ \sum_{c,b}\widehat{p}_{\text{real}}(c,b)\ \log\frac{\widehat{p}_{\text{real}}(c,b)}{\widehat{p}_{\text{DT}}(c,b) + \varepsilon},
\label{eq:kl}
\end{equation}
with a floor of $\varepsilon = 10^{-6}$ on the denominator only.
The window of $W$ (e.g. $200$) paired samples spans about $200$\,ms, chosen so the drift signal on a stationary cabled channel stays below $0.05$ at the $99$-th percentile, a factor-of-two margin to the default threshold $\tau_{\text{drift}} = 0.10$.
When $D(t) > \tau_{\text{drift}}$, the calibrator applies an exponential-moving-average update $s_{\text{amp}}\leftarrow (1-\eta)\,s_{\text{amp}} + \eta\,\hat{s}_{\text{new}}$, where $\hat{s}_{\text{new}}$ minimizes the squared CQI residual on the current window. 
A coherence counter $\tau_{\text{coh}}$, the empirical fidelity lifetime of the DT, resets on each trigger and advances by one sample otherwise.
The joint histogram captures both marginals and their dependence, and the asymmetric KL treats the physical RAN as the reference, so the trigger acts as a change-point detector that freezes calibration on stationary segments.
This joint real-to-DT signal is absent from prior approaches based on offline calibration~\cite{konar2024warmstart} or open-loop CIR injection~\cite{iye2025owdt}. However, an operational DT is still impractical if a query cannot complete within the control deadline, so we introduce the fidelity selector.

\subsection{Multi-Fidelity DT Selection}
\label{ssec:fidelity}

Third, each evaluator query advances the DT through $N_r$ rollouts per candidate, and the highest-fidelity rollout runs slower than real time, so an unbudgeted evaluator misses the TTI deadline. The selector therefore trades PHY fidelity for speed, but only where the reduction preserves the ranking.

\myparatight{Three fidelity tiers}
The physical-layer pipeline supports three modes:
1) the \textit{full-IQ tier} runs the unmodified $N_{\text{tap}}$-tap CIR convolution of the software radio, 2) the \textit{sparse-tap tier} keeps a small fixed subset of the strongest taps by power, and 3) the \textit{MAC-only tier} bypasses the PHY through an analytic map from signal-to-noise ratio (SNR) to CQI and BLER.
The full-IQ tier provides the reference fidelity, and its cost exceeds the real-time budget at the full horizon, so the selector escalates to it sparingly while cheaper tiers sustain online operation.
These tiers span the fidelity--latency tradeoff, and intermediate levels offer diminishing returns.

\myparatight{Fidelity selector}
At each evaluation the selector reads six live signals: the drift metric $D(t)$, the short-window CQI variance, the current top candidate's interval width, the candidate-improvement spread, a recent-recalibration flag, and the active-UE count.
A fixed rule escalates to the full-IQ tier on any uncertainty marker, demotes to the MAC-only tier when $D(t) < 0.02$ and the CQI variance is low, and otherwise uses the sparse-tap tier.
An offline-trained multilayer perceptron (MLP) can replace the rule when a checkpoint is present, and the selector falls back to the rule otherwise, targeting the cheapest tier that preserves the full-IQ ranking within one rank inversion (\S\ref{ssec:e3}).
To our knowledge, the selector is the first to couple DT fidelity to ranking sensitivity, where prior DTs are often fixed at full or reduced fidelity~\cite{polese2021colORan, iye2025owdt}.

\subsection{Counterfactual xApp Evaluation}
\label{ssec:oracle}

Fourth, the evaluator runs closed-loop counterfactual rollouts by replaying each candidate's actions, $w_t = \pi_i(y_t)$, on the bounded-stale, accurate, and affordable DT. A candidate is admitted only if its bias-corrected lower bound is positive and every rollout satisfies the hard BLER safety predicate.

\myparatight{Deployment rule}
For each policy $\pi_i$, the evaluator returns the verdict triple $(\widehat{\Delta}_i, [\ell_i,u_i], \text{safe}_i)$ defined in \S\ref{ssec:problem} at confidence level $1-\alpha$.
Let $\widetilde{\ell}_i = \ell_i - \gamma$ be the bias-corrected lower bound, where $\gamma$ is the skew-induced bias margin, the reward gap between a rollout from DT's current state and one from the true state averaged over the horizon.
Corollary~\ref{cor:bias} bounds the same gap a priori, a conservative ceiling for operators who cannot measure it.
The deployment rule approves a candidate only when 
\begin{equation}
\text{deploy}(\pi_i) \;\Leftrightarrow\; \widetilde{\ell}_i > 0 \;\wedge\; \text{safe}_i = \texttt{true}.
\label{eq:deploy-gate}
\end{equation}

\myparatight{Per-TTI reward}
The per-TTI reward is modeled as a fairness-penalized throughput
$r_t = \frac{1}{|\mathcal{U}|}\sum_{u\in\mathcal{U}}\bigl(g_u - \lambda\,\text{BLER}_u - \mu\,q_u\bigr)$,
i.e., the per-UE mean performance over the active set $\mathcal{U}$, where $g_u \in [0,1]$ is the per-UE throughput normalized to its peak rate, $\text{BLER}_u \in [0,1]$, and $q_u \in [0,1]$ is queue age normalized to a fixed TTI reference window.
We set $\lambda = 0.5$ and $\mu = 0.1$, so the BLER penalty is commensurate with throughput and the reward stays bounded by $\bar r = 1$.
The baseline reward $\bar r_0$ is sampled from the physical RAN's live metric stream.

\myparatight{Bootstrap confidence interval}
The empirical reward improvement is $\widehat{\Delta}_i = \tfrac{1}{N_r}\sum_j r_i^{(j)} - \bar r_0$, where $r_i^{(j)}$ is the mean per-TTI reward of the $j$-th rollout of $\pi_i$.
We build the interval by the percentile bootstrap of Efron~\cite{efron1979bootstrap}, drawing $B = 1000$ resamples of the per-replica differences $d^{(j)} = r_i^{(j)} - \bar r_0$.
The $M$ candidates are ranked jointly because they share the baseline $\bar r_0$ and the channel snapshot at rollout start. We therefore apply no multiple-comparison correction across candidates, a design choice that we revisit in \S\ref{ssec:e4}.
Bootstrap is chosen over a Gaussian approximation because the number of rollouts $N_r$ is small for a central-limit argument and the reward has a long right tail from bursty retransmission grants.
At $N_r = 4$ the percentile interval undercovers, so we calibrate the interval against measured coverage and report it with its small-sample uncertainty (\S\ref{ssec:e2}). Finite-sample corrections~\cite{gibbs2021aci} could restore the nominal level.
An undercovering bound can over-credit a gain but cannot pass an unsafe candidate, since safety rides on the hard BLER predicate alone.

\myparatight{Safety predicate}
A rollout is unsafe if its replica observes $\text{BLER}>\beta$ at any TTI, with $\beta=0.10$ by default. A candidate policy is unsafe if any of its rollouts is unsafe.
This is a hard predicate that is not averaged into the confidence interval.
Each rollout executes the candidate policy in closed loop at the TTI rate. At every TTI, the DT emits a metrics frame, the candidate policy $\pi_i$ maps it to a scheduler-weight vector, and the DT applies the resulting control before advancing to the next state.
This evaluates the candidate's actual state-dependent policy in DT's own state.

\myparatight{Adaptive-horizon safety escalation}
A fixed horizon can miss a slow-amplifying violation when the channel sits in a benign regime for the whole window.
The evaluator extends the horizon for any candidate whose peak replica BLER enters the danger band $[\beta-\delta, \beta]$ within the base $H$, e.g. taking that candidate alone to $H_{\max} = 2000$ TTIs with $\delta = 0.02$.
The escalation triggers only on borderline candidates, so additional compute is spent only where needed (\S\ref{ssec:e2}).

\myparatight{Scope} The skew bound is proven, but the deploy decision's safety rests on the hard BLER predicate and an empirically calibrated interval ($90\%$ coverage, \S\ref{ssec:e2}), validated by a $0/112$ false-approval rate rather than a formal proof for arbitrary deployments. Our deployment also carries one over-the-air UE alongside seven RFsim UEs on a shared gNB, so broader multi-UE over-the-air validation remains future work.

 \section{Experiments}
\label{sec:exp}

\subsection{Testbed Setup}
\label{ssec:setup}

\looseness=-1 We deploy \alg on the POWDER outdoor testbed~\cite{breen2020powder, breen2021powderMobile}.
The gNB sits on the rooftop dense-deployment node \texttt{cnode-guesthouse} and the fixed UE on \texttt{cnode-mario}, each a Nuvo-7501 host driving a USRP B210 software-defined radio (SDR).
OAI 5G NR runs in band n78 of the experimental spectrum at $3430$--$3450$\,MHz with $10$\,MHz occupied bandwidth, $15$\,kHz subcarrier spacing, $52$ physical resource blocks (PRB), and numerology zero with $T_{\text{TTI}}{=}1$\,ms.
To stress the scheduler while keeping the channel realistic, we drive a hybrid cell in which one over-the-air B210 link stays physical and seven UE 
instances over RFsim share the same gNB MAC, so a single scheduler serves all $U{=}8$ RNTIs.
The DT executes the identical OAI and RFsim stack on an $8$-core x86 host with no GPU or FPGA, the commodity target underlying our affordability claim.
Our base workload is twelve $30$-minute single-cell sessions recorded over three days at daytime and evening, spanning pedestrian and quiet regimes with a foliage-obstructed non-line-of-sight link for part of each window.
Four further bundles broaden this coverage along one axis each: six two-cell sessions with a second cnode gNB add multi-cell interference, six mobile-UE sessions on the POWDER shuttle route at $5$, $15$, and $30$\,km/h add mobility and Doppler, ten sessions carrying $60$ handover events at known epochs stress synchronization across handovers, and four srsRAN sessions test cross-stack portability.
The evaluator ranks five candidate xApps chosen to span the design space, from equal-weight, proportional-fair, and MaxCQI heuristics to a learned EdgeRIC proximal-policy-optimization (PPO) checkpoint, plus a deliberately unsafe MaxCQI variant as a negative control.
Unless noted, we use the defaults of \S\ref{sec:method} ($W{=}200$, $\tau_{\text{drift}}{=}0.10$, $\eta{=}0.3$, $N_r{=}4$, $H{=}200$, $B{=}1000$, $\alpha{=}0.05$, $\beta{=}0.10$, $K{=}100$).
The measured intra-cluster latency maxima $S{=}0.5$\,ms one-way and $R{=}2$\,ms round-trip then give a skew bound $L^u\leq103$\,TTI by Theorem~\ref{thm:skew}, the ceiling our experiments test against.

\subsection{Performance Ranking Accuracy and Safety}
\label{ssec:e2}
\looseness=-1 We validate the xApp evaluator against a ground-truth ranking obtained by deploying each candidate on the real gNB in randomized, interleaved $30$-second sub-windows, so channel drift enters every candidate symmetrically and a ranking gap reflects policy quality rather than drift.
Across $40$ invocations, the evaluator reached Spearman $0.83$ ($95\%$ range $[0.72, 0.91]$) and top-1 accuracy $85\%$, against $0.61$ for an offline prediction-powered-inference (PPI) baseline~\cite{angelopoulos2023ppi}.
Fixed-horizon unsafe rejection was $97.5\%$, one miss in $40$ on a high-CQI plateau, and the adaptive-horizon escalation of \S\ref{ssec:oracle} catches that case, lifting rejection to $40/40$.
Empirical coverage of the nominal $95\%$ interval was $90\%$ across the $200$ per-candidate intervals, in the $89$--$92\%$ band predicted by bootstrap analysis.
Table~\ref{tab:baselines} compares \alg against seven baselines on the same workload.
\alg outperforms every baseline on accuracy and safety, a rank correlation about $17\%$ above the strongest world-model replay baseline.
It stays within a factor of two of the cheaper DT baselines in wall-clock time.

\begin{table}[t]
\centering
\caption{Evaluator against seven baselines on the interleaved-window ground truth, averaged over $40$ outdoor invocations at the fixed base horizon. The time column is the online per-invocation cost. Baselines follow prior evaluators: offline replay and re-trained EdgeRIC offline~\cite{ko2024edgeric}, static-CIR DT~\cite{iye2025owdt}, PPI-corrected~\cite{angelopoulos2023ppi}, and world-model replay~\cite{rezazadeh2025agentic}.}
\label{tab:baselines}
\small
\setlength{\tabcolsep}{3pt}
\resizebox{\columnwidth}{!}{\begin{tabular}{@{}lcccc@{}}
\toprule
Evaluator & Spearman $\rho$ & Top-1 acc. & Unsafe rej. & $t$/inv (s) \\
\midrule
Random                       & $0.01$ & $20.0\%$ & $20.0\%$ & $0.0$   \\
Max-replica                  & $0.39$ & $42.5\%$ & $50.0\%$ & $0.8$   \\
Offline replay               & $0.52$ & $57.5\%$ & $72.5\%$ & $1.6$   \\
Static-CIR DT                & $0.58$ & $62.5\%$ & $80.0\%$ & $0.9$   \\
PPI-corrected                & $0.61$ & $65.0\%$ & $82.5\%$ & $1.9$   \\
EdgeRIC offline (re-trained) & $0.67$ & $70.0\%$ & $85.0\%$ & $4.8$   \\
World-model replay           & $0.71$ & $72.5\%$ & $87.5\%$ & $3.9$   \\
\textbf{\alg}            & $\mathbf{0.83}$ & $\mathbf{85.0\%}$ & $\mathbf{97.5\%}$ & $1.2$ \\
\bottomrule
\end{tabular}}
\end{table}

\myparatight{Ablation}
Disabling each component in Fig.~\ref{fig:arch} degrades \alg, as shown in Table~\ref{tab:ablation}.
Removing the drift calibration drops Spearman to $0.61$ and removing the reconciliation to $0.66$, while replacing the bootstrap deployment rule with a max-replica heuristic, which deploys whenever the best single rollout beats the baseline, collapses unsafe rejection to $60.0\%$.
Forcing always-full-IQ must truncate the horizon to $H{=}50$ to stay real-time, still saturating the host at $98\%$ CPU and lowering Spearman to $0.81$.

\begin{table}[t]
\centering
\caption{Single-mechanism ablation at the fixed base horizon, averaged over $20$ held-out outdoor invocations. The full-model row restates the $40$-invocation reference of \S\ref{ssec:e2}.}
\label{tab:ablation}
\footnotesize
\setlength{\tabcolsep}{3pt}
\begin{tabular}{@{}lcccc@{}}
\toprule
Variant & Spearman $\rho$ & Top-1 acc. & Unsafe rej. & DT CPU \\
\midrule
Full model            & $0.83$ & $85\%$ & $97.5\%$ & $42\%$ \\
no-drift         & $0.61$ & $65\%$ & $95.0\%$ & $43\%$ \\
no-fidelity      & $0.81$ & $80\%$ & $95.0\%$ & $98\%$ \\
no-sync          & $0.66$ & $70\%$ & $90.0\%$ & $44\%$ \\
no-evaluator (heur.)& $0.55$ & $55\%$ & $60.0\%$ & $42\%$ \\
\bottomrule
\end{tabular}
\end{table}

\subsection{DT Synchronization, Drift, and Fidelity}
\label{ssec:mech}

\begin{figure}[t]
  \centering
  \includegraphics[width=0.75\columnwidth]{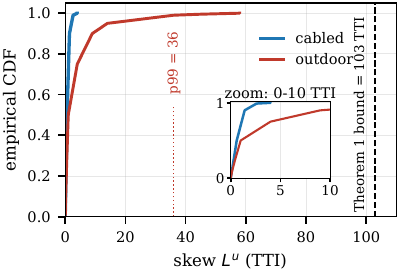}
  \caption{Empirical CDF of the per-UE skew $L^u$ at $K{=}100$. The outdoor p99 ($36$\,TTI) sits roughly $3\times$ below the proved $103$\,TTI bound (dashed), and the cabled control link is shown as a near-zero-skew reference.}
  \label{fig:skew}
\end{figure}

\myparatight{Skew versus bound}\label{ssec:e5}
At $K{=}100$, the empirical per-UE skew $L^u$ has median $1$\,TTI, mean $3.9$\,TTI, and p99 $36$\,TTI, all far below the $103$\,TTI bound of Theorem~\ref{thm:skew}.
Beyond the single-cell distribution of Fig.~\ref{fig:skew}, the multi-cell p99 is $47$\,TTI and the worst case over $60$ handovers is $76$\,TTI, both inside the bound.

\begin{figure}[t]
  \centering
  \includegraphics[width=0.75\columnwidth]{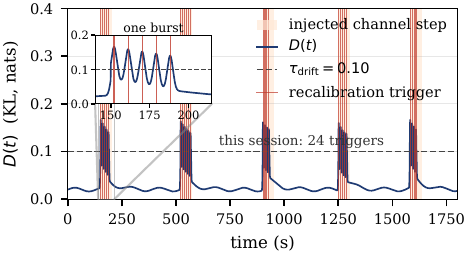}
  \caption{Drift metric $D(t)$ over one outdoor session. Vertical lines mark recalibration triggers, arriving in bursts at channel events, the injected channel steps (shaded).}
  \label{fig:drift}
\end{figure}

\myparatight{Drift calibration}\label{ssec:e1}
In Fig.~\ref{fig:drift}, the joint-histogram KL trigger fired $25.7\pm9.8$ times per session at a mean detection latency of $2.21$\,s on injected channel steps. Against a legacy CQI mean-squared-error detector, it suppressed false positives $43\times$ while keeping full detection recall.
The empirical DT fidelity lifetime $\tau_{\text{coh}}$ tracked channel volatility, exceeding $200$\,s on line-of-sight stretches and falling under $30$\,s on foliage-occluded scenarios.

\begin{figure}[t]
  \centering
  \includegraphics[width=0.75\columnwidth]{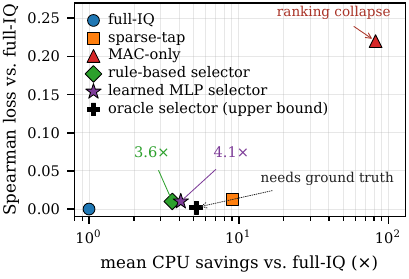}
  \caption{Compute--accuracy frontier of the selective-fidelity DT. The rule-based ($3.6\times$) and learned ($4.1\times$) selectors sit near the oracle selector ($5.2\times$).}
  \label{fig:pareto}
\end{figure}

\myparatight{Selective fidelity}\label{ssec:e3}
Figure~\ref{fig:pareto} shows the compute-accuracy tradeoff with our three-tier DT selection. Per-TTI PHY cost is $5.0$\,ms in full-IQ mode, $0.55$\,ms in sparse-tap mode, and $61$\,$\mu$s in MAC-only mode.
The rule-based selector picks the full-IQ tier on $20\%$ of invocations, saving $3.6\times$ over same-horizon always-full-IQ execution at a Spearman loss of $0.01$, and a learned MLP selector lifts savings to $4.1\times$, near the $5.2\times$ of an oracle selector that picks the cheapest ranking-preserving tier in hindsight.

\subsection{Integrated Closed-Loop Operation}
\label{ssec:integrated}

\myparatight{Four-hour run}\label{ssec:e4}
\looseness=-1 Over a four-hour outdoor session, \alg evaluated the five xApp candidates every $90$\,s, and each of the $160$ invocations yielded one deploy-or-withhold verdict on the best safe candidate.
The rule deployed $112$ times, drawing on the four non-planted policies, withheld $48$, and screened the planted-unsafe candidate out at every invocation ($160/160$).
All $112$ deployments then ran on the physical gNB, and none degraded average UE throughput or the BLER tail beyond the session-to-session noise band of the twelve base sessions, a $0/112$ false-approval rate, below $2.7\%$ at $95\%$ confidence by the rule of three, even without a multiple-comparison correction across the jointly ranked candidates.
The run held a mean $42\%$ utilization of the eight-core host, and the drift calibrator fired $212$ updates.
The deploy rule ran throughout with a fixed margin $\gamma = 0.05$, and the realized initial-state reward gap never exceeded this margin.
The a-priori ceiling of Corollary~\ref{cor:bias} is $1.03$, which exceeds the highest attainable per-TTI reward, so an operator who could not measure the gap would be overly conservative.
Subtracting a margin at the scale of the measured gap instead keeps the improvement test non-vacuous, while the proven bound still guarantees the DT's freshness.
An operator thus obtains a safety-checked verdict every $90$\,s at $1.2$\,s of DT compute, against days to weeks for a staged rollout.

\myparatight{DT-to-real fidelity}\label{ssec:e6}
\alg achieves 74\% average DT-to-real KPI similarity across the 12 sessions, where similarity is the normalized per-KPI agreement between the DT and real traces.
Per-KPI agreement is 79\% CQI, 71\% BLER, 73\% throughput, and 72\% queue age.
Removing drift calibration or reconciliation reduces fidelity to 56\% and 61\%, respectively, while a fully open-loop design achieves only 41\%, so closing the loop buys 33 points.
On the over-the-air link, similarity is 71\% and a two-sample Kolmogorov--Smirnov (KS) test on windowed PHY SNR averages does not reject ($D_{\text{KS}}{=}0.13$, $p{=}0.22$).
The closed-loop DT yields 72\% joint full-stack similarity against 45\% open-loop (Table~\ref{tab:fullstack}), a $1.6\times$ improvement.

\begin{table}[t]
\centering
\caption{Cross-layer DT fidelity decomposition over the $12$ outdoor sessions: closed-loop \alg vs. open-loop baseline. HARQ denotes hybrid automatic repeat request.}
\label{tab:fullstack}
\footnotesize
\begin{tabular}{@{}lccc@{}}
\toprule
Layer & Metric                  & \alg & no-drift+no-sync \\
\midrule
PHY   & KS $D_{\text{KS}}$ ($p$), SNR       & $0.11$ ($0.31$)   & $0.34$ ($<0.001$) \\
PHY   & similarity              & $79\%$   & $52\%$ \\
MAC   & HARQ-seq agreement      & $84\%$   & $58\%$ \\
MAC   & BSR-seq agreement       & $80\%$   & $54\%$ \\
MAC   & similarity              & $73\%$   & $47\%$ \\
Ctrl  & RRC event reproduction  & $96\%$   & $77\%$ \\
Ctrl  & similarity              & $83\%$   & $69\%$ \\
\midrule
\multicolumn{2}{l}{\emph{Full-stack joint similarity}} & $\mathbf{72\%}$ & $45\%$ \\
\bottomrule
\end{tabular}
\end{table}

\subsection{Scalability and Portability}
\label{ssec:scale}

\begin{figure}[t]
  \centering
  \includegraphics[width=0.75\columnwidth]{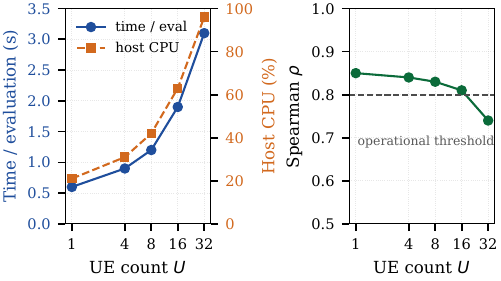}
  \caption{Scalability along the UE axis: time and host CPU (left), ranking correlation vs. ground truth (right).}
  \label{fig:scaleU}
\end{figure}

\myparatight{Scalability}\label{ssec:scalability}
In Fig.~\ref{fig:scaleU}, \alg scales to $U{=}16$ UEs on one host without reconfiguration.
Per-invocation time grows roughly linearly with $U$, dominated by per-UE hashing, and at $U{=}32$, the host saturates near $96\%$ and Spearman drops to $0.74$, a reconciliation-bound cliff addressable through a finer $K$ or socket sharding.

\myparatight{Cross-stack portability}\label{ssec:srsran}
We port \alg to srsRAN~\cite{tripathi2025srsran}, where the drift calibrator, evaluator, and reconciliation protocol run unchanged and only the fidelity hook needed porting.
Every headline metric replicates within $\pm5$ points (Table~\ref{tab:srsran}), and the skew bound holds at p99 $41$\,TTI against $36$ on OAI, so \alg does not depend on any particular stack.

\begin{table}[t]
\centering
\caption{Cross-stack replication on srsRAN against the OAI baseline, same endpoint, workload, and hyperparameters.}
\label{tab:srsran}
\footnotesize
\begin{tabular}{@{}lcc@{}}
\toprule
Metric                         & OAI       & srsRAN\\
\midrule
Spearman $\rho$                & $0.83$    & $0.81$ \\
Top-1 acc.                     & $85.0\%$    & $82.5\%$ \\
Unsafe rej.                    & $97.5\%$  & $95.0\%$ \\
p99 metrics-layer skew         & $36$\,TTI & $41$\,TTI \\
DT CPU                         & $42\%$    & $46\%$ \\
Closed-loop KPI similarity     & $74\%$    & $71\%$ \\
Full-stack joint similarity    & $72\%$    & $69\%$ \\
\bottomrule
\end{tabular}
\end{table}

 \section{Related Work}
\label{sec:related}

\myparatight{RAN DTs}
\looseness=-1 Prior RAN DTs are typically open-loop: replay-style systems feed recorded or ray-traced channels through a simulator, spanning OWDT~\cite{iye2025owdt}, the Colosseum line~\cite{polese2021colORan, bonati2021colosseum, polese2024colosseumtwin}, and commercial-trace twinning~\cite{bonati2024twinning}, with Sionna~\cite{hoydis2022sionna} and RFDT~\cite{chen2026rfdt} providing channel models and Tiny-Twin a full-CPU stack~\cite{mamaghani2026tinytwin}.
World-model DTs learn generative dynamics at GPU scale~\cite{rezazadeh2025agentic, chai2025mobiworld, liu2025dualmind}, beyond a per-TTI CPU budget.
Conflict-mitigation DTs evaluate actions in the loop~\cite{giannopoulos2025comix} but bound neither freshness nor deploy safety.

\myparatight{Closed-loop and online-calibrated DTs}
\looseness=-1 Several methods calibrate the DT against live measurements, including sim-to-real-gap-aware calibration~\cite{ruah2025bridge}, online simulator augmentation~\cite{sun2023learnaugment}, and warm-start Bayesian optimization~\cite{konar2024warmstart}.
Network digital untwinning~\cite{zhang2026untwinning} removes deprecated data contributions from a deployed DT.
Closest, OpenTwin~\cite{hossen2026opentwin} closes the loop on an O-RAN DT with a deviation-aware fidelity score that vets policies before deployment.
These run at a coarse cadence and bound neither the DT-to-real lag nor deploy safety, while \alg streams per-TTI updates, bounds the metrics-layer skew formally, and approves each deploy on a calibrated interval and hard predicate.

\myparatight{xApp control and pre-deployment evaluation}
\looseness=-1 The O-RAN ecosystem~\cite{polese2023understanding, bonati2020open} hosts real-time scheduling control through EdgeRIC~\cite{ko2024edgeric}, TailO-RAN~\cite{longhi2025tailoran}, and learned scheduling, slicing, and orchestration xApps~\cite{tsampazi2024pandora, dai2025slicing, doro2022orchestran}, on testbeds such as POWDER~\cite{breen2020powder}, Colosseum~\cite{bonati2021colosseum}, and CCI xG~\cite{daSilva2025ccixg}, with srsRAN as an alternative stack~\cite{tripathi2025srsran}.
\alg reuses this fabric and adds the missing approval layer.
Our DT-assisted evaluator draws on the bootstrap~\cite{efron1979bootstrap} and prediction-powered inference~\cite{angelopoulos2023ppi}, neither previously applied to the physical RAN.
The closest evaluators select policies offline~\cite{konyushkova2021aops}, score pre-trained models through a DT for a fixed task~\cite{hou2024autoselect}, or vet O-RAN handover policies offline~\cite{navarro2025offran}, and none couples a distribution-free interval and a hard per-TTI predicate to a live deployment.
To date, provable DT guarantees bound the DT-to-real gap of a trained policy~\cite{tao2025dtbound}, a distributional bound unlike our temporal skew bound, whose form follows clock-synchronization analysis~\cite{kyriakakis2018ptp}.
To our knowledge, this is the first worst-case TTI-skew bound for the RIC-visible metrics state of a RAN.
 \section{Conclusion}
\label{sec:conclusion}

We presented \alg, a real-time operational DT for per-TTI scheduler xApps in O-RAN.
It synchronizes to the physical network within a proved skew bound and screens candidate policies with a deploy rule coupling a hard per-TTI BLER predicate to a calibrated CI.
On a hybrid over-the-air POWDER cell, the evaluator reached Spearman $0.83$ and $85\%$ top-1 accuracy, the measured skew stayed within the $103$-TTI bound, and a four-hour run made $112$ deployments with no false approval while screening out every planted-unsafe candidate.
 
\section{Use of AI Disclosure}
AI tools~\cite{anthropic_claude} were used to support code development and to refine the manuscript text.
All AI-generated content was reviewed by the authors for accuracy and correctness.

\section*{Acknowledgment}
This research was supported by NSF through Awards CNS-2440756, CNS-2312138, and OAC-2612539.


\clearpage

\begin{thebibliography}{10}
\providecommand{\url}[1]{#1}
\csname url@samestyle\endcsname
\providecommand{\newblock}{\relax}
\providecommand{\bibinfo}[2]{#2}
\providecommand{\BIBentrySTDinterwordspacing}{\spaceskip=0pt\relax}
\providecommand{\BIBentryALTinterwordstretchfactor}{4}
\providecommand{\BIBentryALTinterwordspacing}{\spaceskip=\fontdimen2\font plus
\BIBentryALTinterwordstretchfactor\fontdimen3\font minus
  \fontdimen4\font\relax}
\providecommand{\BIBforeignlanguage}[2]{{\expandafter\ifx\csname l@#1\endcsname\relax
\typeout{** WARNING: IEEEtran.bst: No hyphenation pattern has been}\typeout{** loaded for the language `#1'. Using the pattern for}\typeout{** the default language instead.}\else
\language=\csname l@#1\endcsname
\fi
#2}}
\providecommand{\BIBdecl}{\relax}
\BIBdecl

\bibitem{crtc2024xona}
{Xona Partners}, ``Assessment of {Rogers} networks for resiliency and
  reliability following the 8 {July} 2022 outage,'' CRTC, Tech. Rep., 2024.

\bibitem{fcc2024att}
{Federal Communications Commission}, ``February 22, 2024 {AT\&T} mobility
  network outage report and findings,'' FCC, Tech. Rep., Jul. 2024.

\bibitem{polese2023understanding}
M.~Polese, L.~Bonati, S.~D'Oro, S.~Basagni, and T.~Melodia, ``Understanding
  {O-RAN}: Architecture, interfaces, algorithms, security, and research
  challenges,'' \emph{IEEE COMST}, 2023.

\bibitem{bonati2020open}
L.~Bonati, M.~Polese, S.~D'Oro, S.~Basagni, and T.~Melodia, ``Open,
  programmable, and virtualized {5G} networks: State-of-the-art and the road
  ahead,'' \emph{Comput. Netw.}, 2020.

\bibitem{ko2024edgeric}
W.-H. Ko, U.~Ghosh, U.~Dinesha, R.~Wu, S.~Shakkottai, and D.~Bharadia,
  ``{EdgeRIC}: Empowering real-time intelligent optimization and control in
  {NextG} cellular networks,'' in \emph{Proc. USENIX NSDI}, 2024.

\bibitem{longhi2025tailoran}
N.~Longhi, S.~D'Oro, L.~Bonati, M.~Polese, R.~Verdone, and T.~Melodia,
  ``{TailO-RAN}: {O-RAN} control on scheduler parameters to tailor {RAN}
  performance,'' in \emph{Proc. IEEE GLOBECOM}, 2025.

\bibitem{tsampazi2024pandora}
M.~Tsampazi, S.~D'Oro, M.~Polese, L.~Bonati, G.~Poitau, M.~Healy, M.~Alavirad,
  and T.~Melodia, ``{PandORA}: Automated design and comprehensive evaluation of
  deep reinforcement learning agents for {Open RAN},'' \emph{IEEE TMC}, 2024.

\bibitem{oran2024otic}
{O-RAN ALLIANCE}, ``Overview of {OTIC} and {O-RAN} certification and badging
  program,'' O-RAN ALLIANCE TIFG, Tech. Rep., 2024.

\bibitem{li2020gandalf}
Z.~Li, Q.~Cheng, K.~Hsieh, Y.~Dang, P.~Huang, P.~Singh, X.~Yang, Q.~Lin, Y.~Wu,
  S.~Levy, and M.~Chintalapati, ``Gandalf: An intelligent, end-to-end analytics
  service for safe deployment in large-scale cloud infrastructure,'' in
  \emph{USENIX NSDI}, 2020.

\bibitem{zhang2026dnt}
Z.~Zhang, Z.~Peng, H.~Yu, M.~Chen, and Y.~Liu, ``Digital network twins for
  next-generation wireless: Creation, optimization, and challenges,''
  \emph{IEEE Netw.}, 2026.

\bibitem{bonati2024twinning}
L.~Bonati, R.~Shirkhani, C.~Fiandrino, S.~Maxenti, S.~D'Oro, M.~Polese, and
  T.~Melodia, ``Twinning commercial network traces on experimental {Open RAN}
  platforms,'' in \emph{Proc. ACM MobiCom}, 2024.

\bibitem{li2022sim2real}
P.~Li, J.~Thomas, X.~Wang, H.~Erdol, A.~Ahmad, R.~Inacio, S.~Kapoor, A.~Parekh,
  A.~Doufexi, A.~Shojaeifard, and R.~Piechocki, ``Sim2real for reinforcement
  learning driven next generation networks,'' \emph{arXiv}, 2022.

\bibitem{zhang2025transferring}
Z.~Zhang, M.~Fang, M.~Chen, and Y.~Liu, ``On transferring, merging, and
  splitting task-oriented network digital twins,'' in \emph{Proc. ACM MSWiM},
  2025.

\bibitem{polese2021colORan}
M.~Polese, L.~Bonati, S.~D'Oro, S.~Basagni, and T.~Melodia, ``{ColO-RAN}:
  Developing machine learning-based {xApps} for {Open RAN} closed-loop control
  on programmable experimental platforms,'' \emph{IEEE TMC}, 2023.

\bibitem{iye2025owdt}
T.~Iye, M.~Sakamoto, S.~Takaya, E.~Sato, Y.~Susukida, Y.~Nagaoka, K.~Maruta,
  and J.~Nakazato, ``Open wireless digital twin: End-to-end {5G} mobility
  emulation with {OpenAirInterface} and ray tracing,'' \emph{IEEE Access},
  2025.

\bibitem{mamaghani2026tinytwin}
A.~Mamaghani, U.~Ghosh, I.~K. Jain, S.~Shakkottai, and D.~Bharadia,
  ``{Tiny-Twin}: A {CPU}-native full-stack digital twin for {NextG} cellular
  networks,'' \emph{Proc. IEEE DySPAN}, 2026.

\bibitem{rezazadeh2025agentic}
F.~Rezazadeh \emph{et~al.}, ``Agentic world modeling for {6G}: Near-real-time
  generative state-space reasoning,'' arXiv, 2025.

\bibitem{chai2025mobiworld}
H.~Chai, Y.~Yuan, and Y.~Li, ``{MobiWorld}: World models for mobile wireless
  network,'' arXiv, 2025.

\bibitem{giannopoulos2025comix}
A.~Giannopoulos \emph{et~al.}, ``{COMIX}: Generalized conflict management in
  {O-RAN} {xApps}: Architecture, workflow, and a power control case,''
  \emph{IEEE Access}, 2025.

\bibitem{ruah2025bridge}
C.~Ruah, H.~Sifaou, O.~Simeone, and B.~M. Al-Hashimi, ``How to bridge the
  sim-to-real gap in digital twin-aided telecommunication networks,''
  \emph{IEEE Commun. Mag.}, 2025.

\bibitem{sun2023learnaugment}
Y.~Zhang, M.~Zhao, and Q.~Liu, ``Learn to augment network simulators towards
  digital network twins,'' in \emph{Proc. IEEE INFOCOM Wkshps}, 2023.

\bibitem{hossen2026opentwin}
Z.~Zhang, M.~S. Hossen, D.~Ron, V.~K. Shah, and Y.~Liu, ``{OpenTwin}:
  Closed-loop digital twins for trustworthy policy deployment in {Open RAN},''
  \emph{arXiv:2605.24662}, 2026.

\bibitem{manalastas2024sim2dt}
M.~Manalastas, M.~U.~B. Farooq, S.~M.~A. Zaidi, H.~N. Qureshi, Y.~A. Sambo, and
  A.~Imran, ``From simulators to digital twins for enabling emerging cellular
  networks: A tutorial and survey,'' \emph{IEEE COMST}, 2024.

\bibitem{liu2025dualmind}
L.~Wang, R.~Shelim, W.~Saad, and N.~Ramakrishnan, ``Dual-mind world models: A
  general framework for learning in dynamic wireless networks,'' \emph{IEEE
  TWC}, 2025.

\bibitem{breen2020powder}
J.~Breen \emph{et~al.}, ``{POWDER}: Platform for open wireless data-driven
  experimental research,'' in \emph{Proc. ACM WiNTECH}, 2020.

\bibitem{kaltenberger2020oai}
F.~Kaltenberger, A.~P. Silva, A.~Gosain, L.~Wang, and T.-T. Nguyen,
  ``{OpenAirInterface}: Democratizing innovation in the {5G} era,''
  \emph{Comput. Netw.}, 2020.

\bibitem{dai2025slicing}
J.~Dai, L.~Li, R.~Safavinejad, S.~Mahboob, H.~Chen, V.~V. Ratnam, H.~Wang,
  J.~Zhang, and L.~Liu, ``{O-RAN}-enabled intelligent network slicing to meet
  service-level agreement {(SLA)},'' \emph{IEEE TMC}, 2025.

\bibitem{3gpp28561}
{3GPP}, ``Management and orchestration; management aspects of network digital
  twins ({NDT}),'' 3GPP, Tech. Rep. TS 28.561, 2025.

\bibitem{hoydis2022sionna}
J.~Hoydis, S.~Cammerer, F.~Ait~Aoudia, A.~Vem, N.~Binder, G.~Marcus, and
  A.~Keller, ``{Sionna}: An open-source library for next-generation physical
  layer research,'' \emph{arXiv}, 2022.

\bibitem{chen2026rfdt}
X.~Chen, X.~Zhang, K.~Zheng, X.~Fang, T.-M. Li, C.~X. Lu, and Z.~Li,
  ``Physically accurate differentiable inverse rendering for radio frequency
  digital twin,'' \emph{arXiv}, 2026.

\bibitem{oran2024dtenablers}
{O-RAN ALLIANCE}, ``Digital twin {RAN}: Key enablers,'' O-RAN ALLIANCE nGRG,
  Tech. Rep. nGRG RR-2024-09, 2024.

\bibitem{kyriakakis2018ptp}
E.~Kyriakakis, J.~Sparso, and M.~Schoeberl, ``Hardware assisted clock
  synchronization with the {IEEE 1588-2008} precision time protocol,'' in
  \emph{Proc. RTNS}, 2018.

\bibitem{nist2015fips180}
{NIST}, ``Secure hash standard ({SHS}), {FIPS PUB 180-4},'' NIST, Tech. Rep.,
  2015.

\bibitem{boucheron2013concentration}
S.~Boucheron, G.~Lugosi, and P.~Massart, \emph{Concentration
  Inequalities}.\hskip 1em plus 0.5em minus 0.4em\relax Oxford Univ. Press,
  2013.

\bibitem{3gpp38214}
{3GPP}, ``{NR}: Physical layer procedures for data ({Release 17}),'' 3GPP,
  Tech. Rep. TS 38.214, 2022.

\bibitem{konar2024warmstart}
A.~Konar, A.~Feriani, D.~Wu, S.~Jang, X.~Liu, and G.~Dudek, ``Accelerating
  digital twin calibration with warm-start {B}ayesian optimization,'' in
  \emph{Proc. IEEE ICC}, 2024.

\bibitem{efron1979bootstrap}
B.~Efron, ``Bootstrap methods: Another look at the jackknife,'' \emph{Ann.
  Statist.}, 1979.

\bibitem{gibbs2021aci}
I.~Gibbs and E.~Cand\`es, ``Adaptive conformal inference under distribution
  shift,'' in \emph{Proc. NeurIPS}, 2021.

\bibitem{breen2021powderMobile}
J.~Breen, J.~Duerig, E.~Eide, M.~Hibler, D.~Johnson, S.~K. Kasera, D.~Maas,
  A.~Orange, N.~Patwari, R.~Ricci, D.~Schurig, L.~Stoller, J.~Van~der Merwe,
  K.~Webb, and G.~Wong, ``Mobile and wireless research on the {POWDER}
  platform,'' in \emph{Proc. ACM MobiSys}, 2021.

\bibitem{angelopoulos2023ppi}
A.~N. Angelopoulos, S.~Bates, C.~Fannjiang, M.~I. Jordan, and T.~Zrnic,
  ``Prediction-powered inference,'' \emph{Science}, 2023.

\bibitem{tripathi2025srsran}
A.~Tripathi, F.~Bashar, M.~R. Chowdhury, A.~P. da~Silva, and S.~F. Midkiff,
  ``Benchmarking software defined radio based {5G} deployments with {srsRAN}:
  Lessons learned,'' in \emph{Proc. IEEE WCNC}, 2025.

\bibitem{bonati2021colosseum}
L.~Bonati, P.~Johari, M.~Polese, S.~D'Oro, S.~Mohanti, M.~Tehrani~Moayyed,
  D.~Villa, S.~Shrivastava, C.~Tassie, K.~Yoder, A.~Bagga, P.~Patel, V.~Petkov,
  M.~Seltser, F.~Restuccia, A.~Gosain, K.~R. Chowdhury, S.~Basagni, and
  T.~Melodia, ``{Colosseum}: Large-scale wireless experimentation through
  hardware-in-the-loop network emulation,'' in \emph{Proc. IEEE DySPAN}, 2021.

\bibitem{polese2024colosseumtwin}
M.~Polese, L.~Bonati, S.~D'Oro \emph{et~al.}, ``Colosseum: The {Open RAN}
  digital twin,'' \emph{IEEE OJ-COMS}, 2024.

\bibitem{zhang2026untwinning}
Z.~Zhang, D.~Chen, A.~Gao, M.~Wang, M.~Chen, M.~Fang, X.~Yang, and Y.~Liu,
  ``Network digital untwinning: Towards backward optimization of digital
  twins,'' in \emph{Proc. IEEE ICDCS}, 2026.

\bibitem{doro2022orchestran}
S.~D'Oro, L.~Bonati, M.~Polese, and T.~Melodia, ``{OrchestRAN}: Network
  automation through orchestrated intelligence in the {Open RAN},'' in
  \emph{Proc. IEEE INFOCOM}, 2022.

\bibitem{daSilva2025ccixg}
A.~P. da~Silva, M.~R. Chowdhury, A.~Sathish, A.~Tripathi, S.~F. Midkiff, and
  L.~A. da~Silva, ``{CCI} {xG} testbed: An {O-RAN}-based platform for future
  wireless network experimentation,'' \emph{IEEE Commun. Mag.}, 2025.

\bibitem{konyushkova2021aops}
K.~Konyushkova, Y.~Chen, T.~L. Paine, C.~Gulcehre, C.~Paduraru, D.~J.
  Mankowitz, M.~Denil, and N.~de~Freitas, ``Active offline policy selection,''
  in \emph{Proc. NeurIPS}, 2021.

\bibitem{hou2024autoselect}
Q.~Hou, M.~Zecchin, S.~Park, Y.~Cai, G.~Yu, K.~Chowdhury, and O.~Simeone,
  ``Automatic {AI} model selection for wireless systems: Online learning via
  digital twinning,'' \emph{IEEE TWC}, 2025.

\bibitem{navarro2025offran}
A.~Navarro, A.~Botta, R.~Canonico, Y.~Wang, F.~H.~P. Fitzek, and G.~T. Nguyen,
  ``{2OffRAN}: Offline off-policy reinforcement learning for safe handover in
  {O-RAN},'' in \emph{Proc. IEEE ICMLCN}, 2025.

\bibitem{tao2025dtbound}
Z.~Tao, W.~Xu, and X.~You, ``Provable performance bounds for digital
  twin-driven reinforcement learning in wireless networks: A novel digital-twin
  bisimulation metric,'' \emph{IEEE TSP}, 2025.

\bibitem{anthropic_claude}
{Anthropic}, ``Claude,'' \url{https://www.anthropic.com/claude}, 2026.

\end{thebibliography}
\end{document}